\documentclass[fleqn,usenatbib]{mnras}

\usepackage[T1]{fontenc}
\usepackage{graphicx}
\usepackage{amsmath}
\usepackage{hyperref}
\usepackage{xcolor}
\usepackage{subcaption}
\usepackage{lineno}
\newcommand{\appref}[1]{Appendix~\ref{#1}}

\usepackage{newtxtext,newtxmath}

\title[TESS Scaling of Mini-Neptune Radius]{TESS Reveals the Scaling Between Planet Size and Stellar Mass at the Extremes of the Main Sequence}

\author[D. C. Yaptangco et al.]{
Dana Clarice Yaptangco,$^{1,2}$\thanks{E-mail: d.yaptangco24@imperial.ac.uk}
Gijs D. Mulders,$^{2}$
Harshitha M. Parashivamurthy$^{3}$
\\
$^{1}$Department of Physics, Imperial College London, UK\\
$^{2}$Instituto de Astrofísica, Pontificia Universidad Católica de Chile, Santiago, Chile\\
$^{3}$Departamento de Astronomía, Universidad de Chile, Santiago, Chile
}

\pubyear{2026}
\date{}
\begin{document}

\label{firstpage}

\maketitle

\begin{abstract}
The relation between the sizes of planets and the masses of the stars they orbit provide key constraints on planet formation and evolution. Planets around more massive stars are expected to be more massive because they form in more massive discs, as is indeed observed for giant planets that occur more frequently around higher-mass stars. For planets smaller than Neptune however, the trend is less clear or even contradictory: there are more sub-Neptunes around lower mass stars, and the sizes of sub-Neptunes in the Kepler planet survey did not show a clear increase in the spectral range K to late F. In this work, using the Transiting Exoplanet Survey Satellite (TESS) Objects of Interest (TOIs) we identify a trend between the median size of mini-Neptunes (between 1.8-4 Earth Radii) and their stellar host's effective temperature, but only around small M dwarf stars (Teff 3000-4000K) and large F type stars (Teff 6500-7000K), while the radius in the intermediate region (4000-6500 K) is consistent with being flat. We validate our results by conducting injection and recovery tests across 664 TESS stars between 3000K-7000K and applying the corresponding completeness corrections. Based on model comparison, we robustly detect a decrease for M dwarfs and tentatively detect an increase for F stars. This trend fulfils the expectation that planet size scales with stellar mass. One explanation for the observed flattening of the planet radius dependence with stellar mass in the intermediate region is that the stellar mass-planet radius trend is modulated by effects of photoevaporation.
\end{abstract}


\section{Introduction}
\label{sec:introduction}

Accurate observations of planet properties are necessary to understand the true underlying population of exoplanets and their parameters, informing planet formation theory and models. The launch of large scale planet surveys like the Kepler Missions \citep{Borucki2010, Howell2014} and the Transiting Exoplanet Satellite Survey \citep{Ricker2015} have accelerated the emergence of studies that probe general trends in planet formation and evolution as opposed to the study of individual planets. With this information, we are able to derive occurrence rates of populations across FGKM stars \citep{Mulders2015b, Kunimoto2020, Petigura2022, Hardegree-Ullman2025}.

\begin{figure*}
\centering
\includegraphics[width=\textwidth]{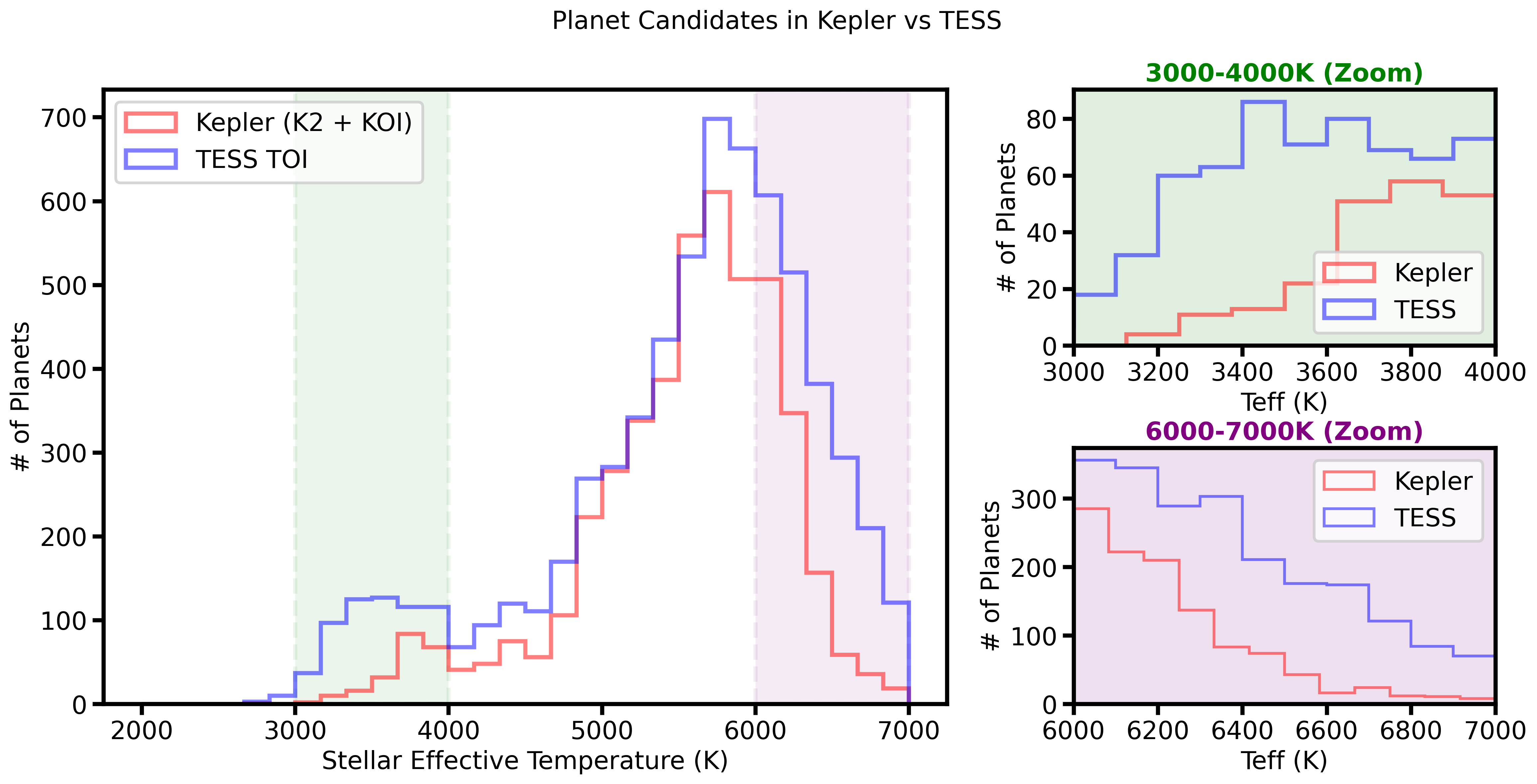}
\caption{Distributions of Planet Candidates across stellar effective temperature, comparing between Kepler and TESS. Note that the TESS planet candidates are more abundant for small M dwarfs (between 3000-4000K) and for large F stars (between 6000-7000K) compared to Kepler+K2 planet candidates, which enables this study.}
\label{fig:dist}
\end{figure*}

With the introduction of the \textit{GAIA} \citep{GaiaCollab2016} and Kepler telescopes which more precisely defined stellar radii, we are able to further constrain planet sizes \citep{Berger2023}. These measurements are necessary to characterise distinct features in the distribution of planets, such as the `radius valley' \citep{Fulton2017} and the `radius cliff' \citep{Kite2019}. 
The radius valley as a feature has been well-characterised, and its behavior across spectral type has also been studied \citep{Wu2019, Parashivamurthy2025, Gillis2026}. The radius cliff, which is less well understood, is loosely located in the region between 2-4 Earth radii, where there is a steep drop-off in planet occurrence before eventually increasing again for Jupiter sized planets \citep{Kite2019, Lee2025}. 

Between the radius valley and the radius cliff exists the population that we focus on in this work, mini-Neptunes. Studying the distribution of mini-Neptunes can help us fill a gap in knowledge about the scaling of planet size with spectral type across the entire main sequence. We focus on mini-Neptunes in this study because they provide the largest available sample to do this type of analysis, as we are not able to as accurately probe the smaller end of planet occurrence of super-Earths due to their lower detection efficiency.


Previous observations of exoplanet distributions for different spectral types include those by the California Planet Survey that more giant planets form around large F-A type stars \citep{Johnson2010}, by the TRAPPIST telescope that found that many small, Earth-sized planets can form in systems around late type M dwarf stars \citep{Gillon2017}, by the CARMENES Survey which found that M dwarfs host fewer giant planets and more earth and super-earth sized planets \citep{Sabotta2021}, and by the Kepler Survey which found that there are fewer mini-Neptunes around M dwarfs \citep{Dressing2013, Hsu2020, Kunimoto2020}. 

These observations follow an expected trend: that large planets would form around large stars, and smaller planets would form around small stars– due to the fact that more massive protoplanetary discs contain more material, creating larger stars and larger planets. This has been supported by research such as \cite{Lopez2014, Lozovsky2021} which find that planets are larger around more massive stars due to larger H/He envelopes.

Previously, using the Kepler telescope transit survey, we have observed thousands of exoplanets of different sizes around stars across the main sequence, from early type M dwarfs to G stars. The positive correlation between planet size and stellar mass was expected to be observed, but there was no discernible trend \citep{Mulders2015}. There were, however, some indications of a lack of mini-Neptunes around M dwarfs in Kepler, \citep{Dressing2013}, as well as an indication that planets continue to get smaller around lower-mass M dwarfs \citep{Morton2014}, but these were done with sample sizes of $\sim$50 M dwarf stars. 

More recently, work done using the California Kepler Survey did detect the expected positive trend across spectral type for mini-Neptunes, with three bins across the M to F spectral range. They found a shallow slope of $\alpha = \frac{d \log R_p}{d \log M_\star} = 0.23 \pm 0.04$ \protect\citep{Petigura2022}.

In this work, we aim to do an analysis of these competing results, but using the larger dataset from the Transiting Exoplanet Satellite Survey, which also probes smaller M dwarfs (Teff 3000-4000K) and larger F stars (Teff 6000-7000K) in larger numbers than the Kepler Survey did, as shown in \autoref{fig:dist}.

We present an empirical analysis of the relationship between the radii of mini-Neptunes and the masses of their host stars using data from the NASA Exoplanet Archive TESS Objects of Interest (TOIs). To verify that our results are not affected by detection biases due to different sizes and luminosity of host stars with different effective temperatures, we apply a completeness correction based on an injection-and-recovery analysis of transit signals in lightcurves derived from the TESS Candidate Target List (CTL), which have been selected to be a representative sample of stars compared to the TOI list. We follow a similar methodology to previously published injection and recovery studies \citep{ Ment2023, Giacalone2024, Yaptangco2025}.

The manuscript is organized as follows. In \autoref{sec:injection_recovery}, we describe our sample selection to perform completeness corrections and our methodology for injecting transit signals and blind recovery using transit detection algorithms. In \autoref{sec:completeness}, we apply correction effects based on the results from the injection-and-recovery and discuss the impacts on the mini-Neptune completeness. In \autoref{sec:results}, we show the trend we observe in completeness corrected mini-Neptune radius across spectral type. In \autoref{sec:implications}, we discuss the planet formation implications based on the relationship between mini-Neptunes and the masses of their host stars. In \autoref{sec:conclusion}, we summarize our findings and present conclusions.

\section{Injection and Recovery}
\label{sec:injection_recovery}

In order to correct the sample for observing biases due to differences in planet detectability across stellar radii and luminosities, we ran injection and recovery tests on a control sample without planets that has similar properties to the 673 TOI mini-Neptune host stars.

\subsection{Planet sample}
\label{sec:planet_sample}
We downloaded the NASA Exoplanet Archive TESS Objects of Interest (TOI) list for April of 2025. We only used data of mini-Neptune sized planets, defined in this work as between 1.8-4 Earth radii, which gives us an initial sample of 1098 planets. We set the lower bound as 1.8 as it is the location of the radius valley of FGK stars, and is conservative for the radius valley of M stars \citep{Fulton2017, Parashivamurthy2025}. We also checked that using an empirical lower radius boundary \citep{Ho2023} based on stellar mass does not affect the conclusions of this paper. When implementing a lower radius boundary based on this work, the changes in median planet radius as shown in \autoref{fig:relation} are within 3\%. We also tested that our results are valid for small departures from these values including lower bounds of 1.5 to 2 Earth radii. We purposefully do not include super-Earths in our sample because they are detectable to much smaller radii around M dwarf stars and more likely to bias the radius distribution. We include planets with orbital periods between  .6 to 25 days, which leaves 906 planets. The planet sample orbital period range, on the low end at .6 days, is driven by the default lowest period value which TransitLeastSquares searches for. The upper end of 25 days is driven by our desire to search for planets that would have at least one transit within a TESS sector. This number was originally 28 to reflect the exact sector length, but was cut down after changing the method of binning planets. We also remove any planets that are not detectable by our recovery algorithm, which is detailed in \autoref{sec:pipeline validation}, leaving 713 planets. After removing false positive (FP), false alarm (FA), and ambiguous (APC) planets, we are left with 687 mini-Neptune sized TOIs across stellar effective temperatures 3000-7000K. The last cut made is to remove any planets around hosts with a TESS magnitude greater than 13, leaving 673 planets.

\subsection{Pipeline validation}
\label{sec:pipeline validation}
To build a valid pipeline for completeness corrections of the TOI stars that host mini-Neptunes, we designed the recovery stage of the pipeline using \texttt{transitleastsquares} \citep{Hippke2019}, which is a software that searches for transit-shaped features within lightcurves, on the TOI planet-hosting lightcurves directly, without any injected planets. We use the long cadence TESS-SPOC lightcurves of the TOI stars and recover all signals $\ge 7$ Signal Detection Efficiency (SDE), which is exactly the same way we do the recovery for the injection and recovery sample stars. An SDE of 7 corresponds to a 1\% false alarm probability in a white-noise lightcurve, which will be optimistic for the partially correlated noise of a true lightcurve. Planets are classified as ``successfully'' detected if the true period is detected with $SDE \ge 7$.  Using this method, we are able to successfully recover $\sim$80\% of the TOI mini-Neptune planets, demonstrating that our methodology is valid for applying completeness corrections to the TOI list. For all of the analysis, we only use the $\sim$80\% of TOIs for which our detection method recovers the planet.

\begin{figure}
\centering
\includegraphics[width=\columnwidth]{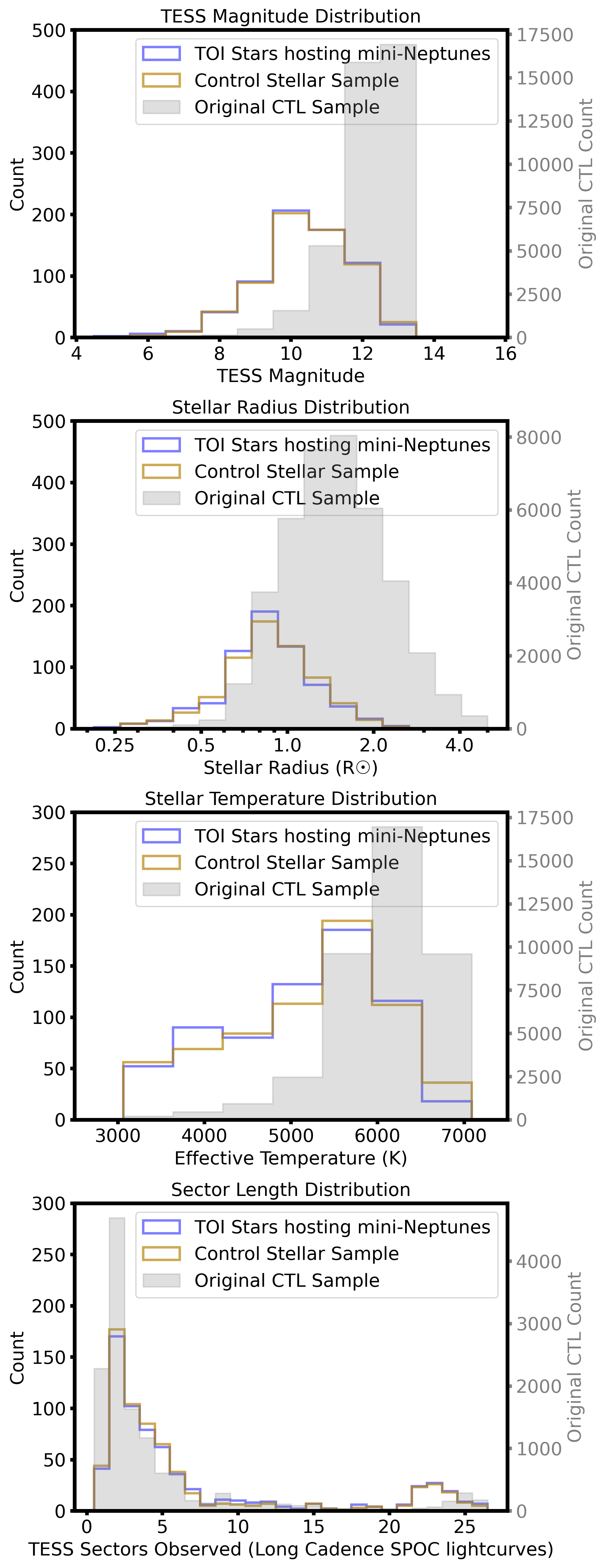}
\caption{Histograms comparing the distributions of TOIs that host mini-Neptunes versus our stellar sample for injection and recovery. In grey, corresponding to the righthand y-axis, is the unfiltered CTL sample that we drew our control stellar sample from. Our stellar sample contains no known planets. The distributions of TESS Magnitude, Stellar Radius, Effective Temperature, and Number of TESS Sectors Observed are similarly distributed between the TOI mini-Neptunes host stellar sample and our control stellar sample.}
\label{fig:sample}

\end{figure}

 \subsection{Stellar Sample}
Next, in order to conduct the full injection and recovery tests, we first generated a representative sample of stars that resembles the stars of our TOI sample (\autoref{sec:planet_sample}) to perform the injections. To generate this sample of representative stars that host no planets, we produced a list of TESS stars derived from the Candidate Target List (CTL), giving it the same distribution of TESS magnitudes and stellar radii as the TOI list, as shown in \autoref{fig:sample}. We do this using bins in TESS magnitude of width 1 and bins in stellar radii of width .09 log space solar radii. We also show that this sample is representative of the range of Effective Temperatures of the TOI list. 

Using this approach, the number of sectors between the control list and TOI list is inherently different, since more TOIs are found in the Continuous Viewing Zone (CVZ) of TESS. Therefore, we modify the sample to be representative in terms of sector length as well. In order to accomplish this, using the lightkurve Python package, we retrieved the number of long cadence TESS-SPOC sectors that each TOI and control sample star has, and then independently of other parameters, cut down the number of stars in the control sample to obtain the same distribution of sectors corresponding to the TOI stars. This left us with 664 stars without any known planets to conduct our injection and recovery tests, compared to our TOI list of 673 planets. In \autoref{fig:sample}, we include the distributions of stellar parameters. To verify that the distributions are sufficiently similar, we provide the results of KS tests for each of the parameters in \autoref{tab:ks_test}.

\begin{table}
\centering
\caption{KS test p-value results that show the likelihood that our TOI stars and control stars are drawn from the same parent sample, to show similarity between samples.}
\begin{tabular}{lc}
\hline
Parameter & KS $p$-value \\
\hline
TESS magnitude ($T_{\rm mag}$) & 0.923 \\
Stellar radius ($R_\star$) & 0.687 \\
Sector length & 0.502 \\
Effective temperature ($T_{\rm eff}$)$^\dagger$ & 0.202 \\
\hline
\end{tabular}
\label{tab:ks_test}
\vspace{1mm}

\footnotesize{$^\dagger$ Not directly matched by our procedure.}
\end{table}

\begin{figure}
\centering
\includegraphics[width=\columnwidth]{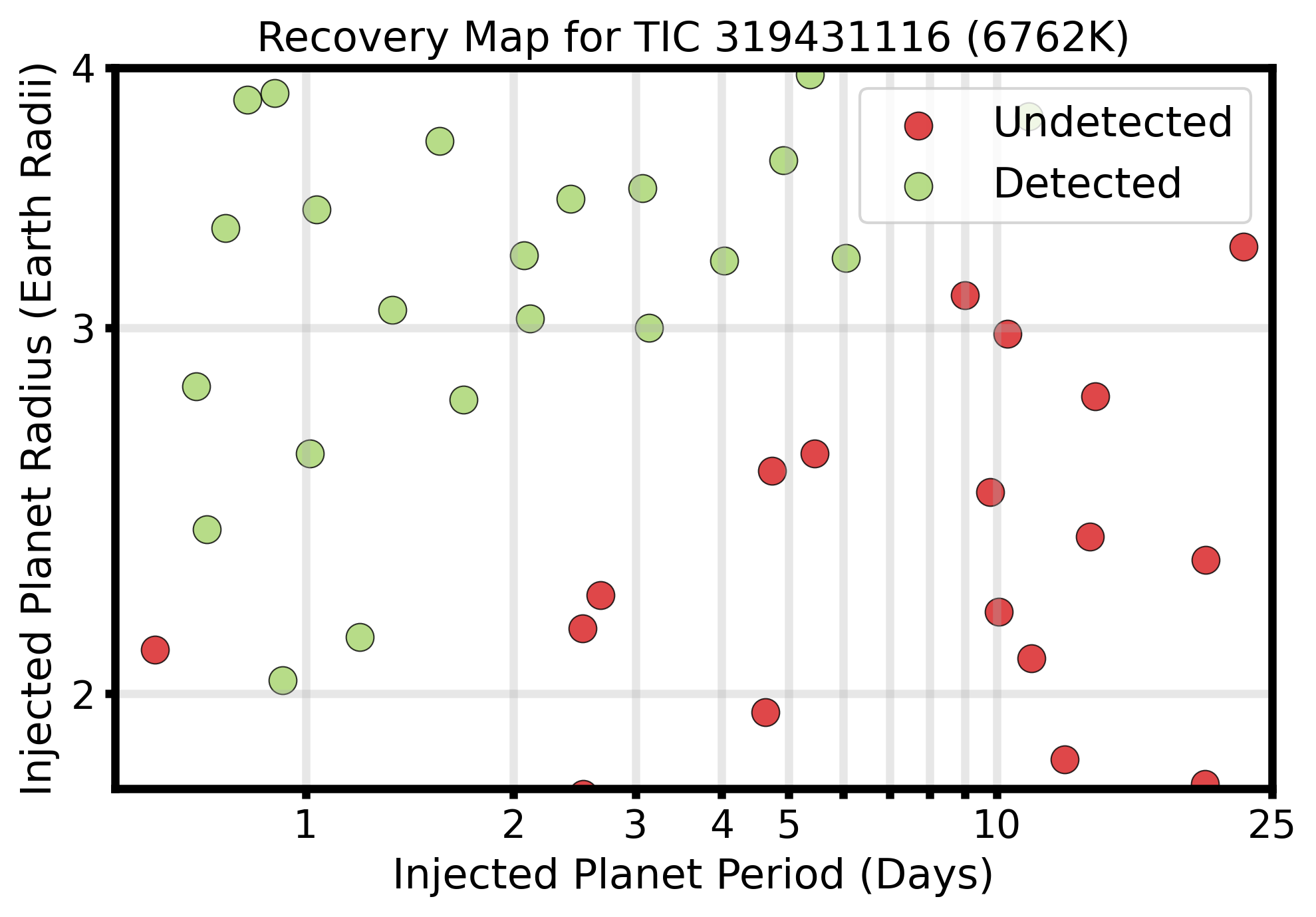}
\caption{Example of simulated injected planets into one TESS lightcurve (TIC 319431116). Dots in green are detected and dots in red are not detected by our recovery pipeline as detailed in \autoref{sec:recovery}.}
\label{fig:injects}

\end{figure}

\begin{figure*}
\centering
\includegraphics[width=\textwidth]{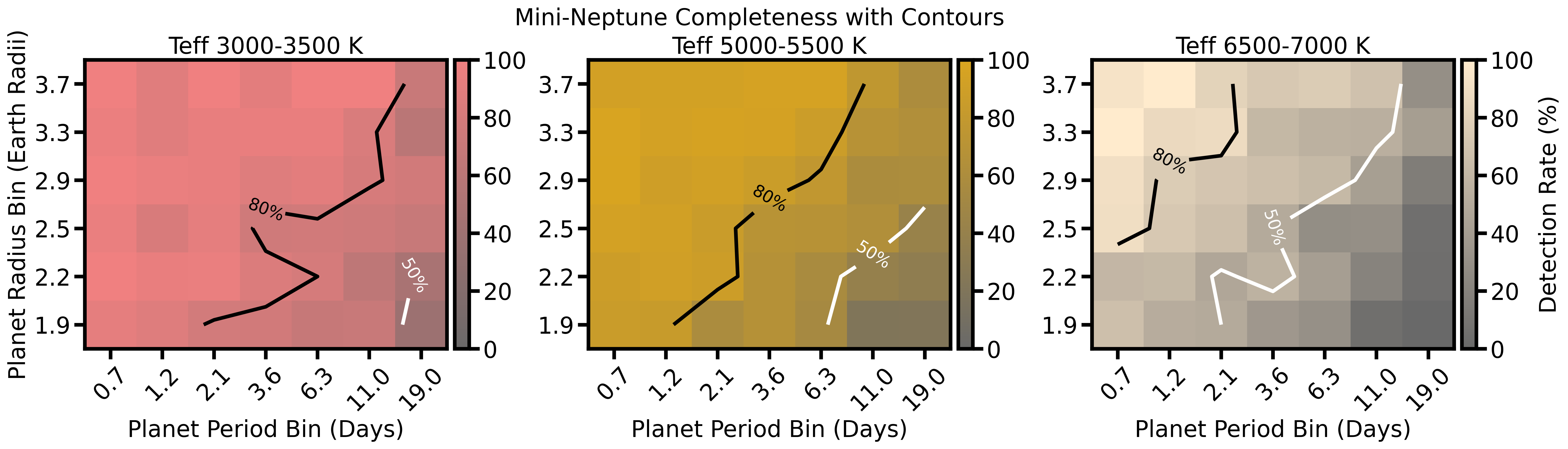}
\caption{Sample of our completeness maps across spectral type, with contour lines that follow the 50\% and 80\% recovery lines, respectively. The detection contours shift towards larger radii and shorter periods for hotter stars.}
\label{fig:completeness}
\end{figure*}

\begin{figure*}
\centering
 \includegraphics[width=\textwidth]{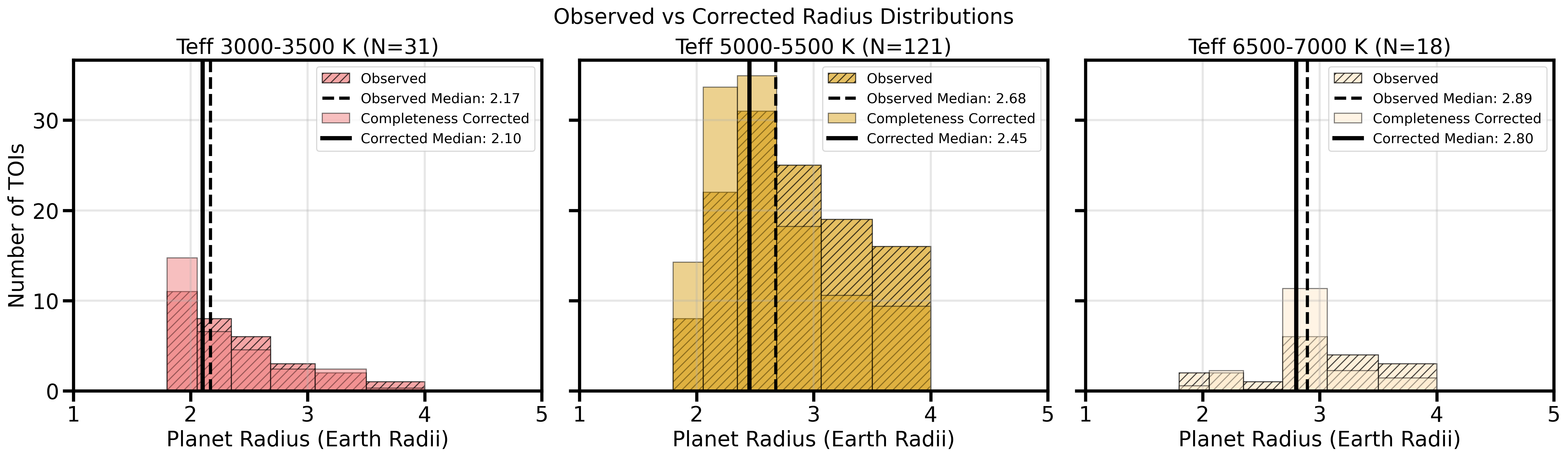}
\caption{Sample of planet radius histograms across spectral type, showing observed versus completeness corrected versions. All of the corrections shift the median planet size per effective temperature bin to be smaller. However, the shifts are typically small for mini-Neptunes, and fairly consistent across spectral types.}
\label{fig:hist}
\end{figure*}

\subsection{Injection}
To inject synthetic planets into our sample of CTL stars, we create a grid in log-space of periods between 0.6-25 days, and in log-space of planet radii between 1.8-4 Earth radii. We then create a planet transit signal using the \texttt{batman} Python package that is randomly placed within the period/radius bin, with a randomized impact parameter between $0 - 0.9$. We only consider eccentricities of 0. The fake planet is then injected into the long cadence TESS-SPOC data, with a randomized t0 between 0 and the planet’s period. This is done $\sim$30 times per star. Originally this corresponded to one injection per period/radius bin, but for our analysis is less due to re-binning. A visualization of this process is shown in \autoref{fig:injects}. 

\subsection{Recovery}
\label{sec:recovery}
Once the injections are completed, we move onto the blind recovery stage. The recovery pipeline was designed to recover the existing TOIs in our sample, as detailed in \autoref{sec:pipeline validation}. We did not implement a full vetting system because we are not aiming to discover new planets, but only to verify that real/synthetic signals would be detectable by our pipeline. Therefore, we simply consider an injected planet detectable if it is among the significant signals. We use the \texttt{transitleastsquares} Python package to search for any period signals with an SDE $\ge 7$. We flag all periods with signals above 7 SDE as a potential planet detection.

Once the injection and recovery stages are complete, we do basic vetting of the potential planet detections. We run \texttt{transitleastsquares} on all the stars in our control sample without any injections in order to identify any signals that are inherent to the star / un-detected planets and would potentially create false positive signals. We remove all potential planet detections with periods within $\pm$0.1\% of days of the signals identified as false positive signals from this step.

Using the resulting list of periods with SDE $\ge 7$, we go on to define injected planets as detections or non-detections. This is done by comparing the true period of the injected planet to all of the SDE signals$\ge 7$ that are not already flagged as false positives from the step above. Periods of SDE $\ge 7$ within $\pm$0.1\% days of the true period are marked as detections. (This method leaves us with many “false positive” detections of SDE $\ge 7$, but we assume that in a detailed planet vetting code, that most of these false signals would be removed.) A sample of the resulting averaged completeness maps from this process are shown in \autoref{fig:completeness}.

\section{Completeness Corrections}
\label{sec:completeness}

With our completeness maps generated as detailed in \autoref{sec:recovery}, we are able to account for detection efficiency in our mini-Neptune population. A sample of our resulting heatmaps is shown in \autoref{fig:completeness}. In order to apply our completeness corrections to the TOIs to determine the underlying planet distribution, we define the corresponding period/radius/temperature bin of the completeness maps of each TOI. Then, we weight each TOI by the inverse of the detection percentage of the cell.

\begin{equation}
w_i = \frac{1}{C(R_i, P_i, T_{\mathrm{eff},i})\,P_{\mathrm{tr},i}},
\label{eq:weight}
\end{equation}

where $w_i$ is the weight of individual TOI planets, $C(R_i, P_i, T_{\mathrm{eff},i})$ is the completeness for the radius-period cell of the respective effective temperature map, and $P_{\mathrm{tr}}$ is the transit probability based on the geometry of the system

\begin{equation}
P_{\mathrm{tr}} \;=\; \frac{R_\star - R_p}{a}.
\label{eq:transit_probability}
\end{equation}

Grazing transits are not considered. A sample of the observed planet radii versus the completeness corrected radius distribution is shown in \autoref{fig:hist}.

Using the individual weights of TOI planets we can calculate the relative occurrence rate for each cell by adding up the weights of the corresponding TOIs

\begin{equation}
f_{\mathrm{occurrence}}(R,P)
=
\sum_{i \in (R,P)}
\frac{1}{C(R_i, P_i, T_{\mathrm{eff},i})\,P_{\mathrm{transit},i}}.
\label{eq:focc}
\end{equation}

\begin{figure*}
\centering
\includegraphics[width=\textwidth]{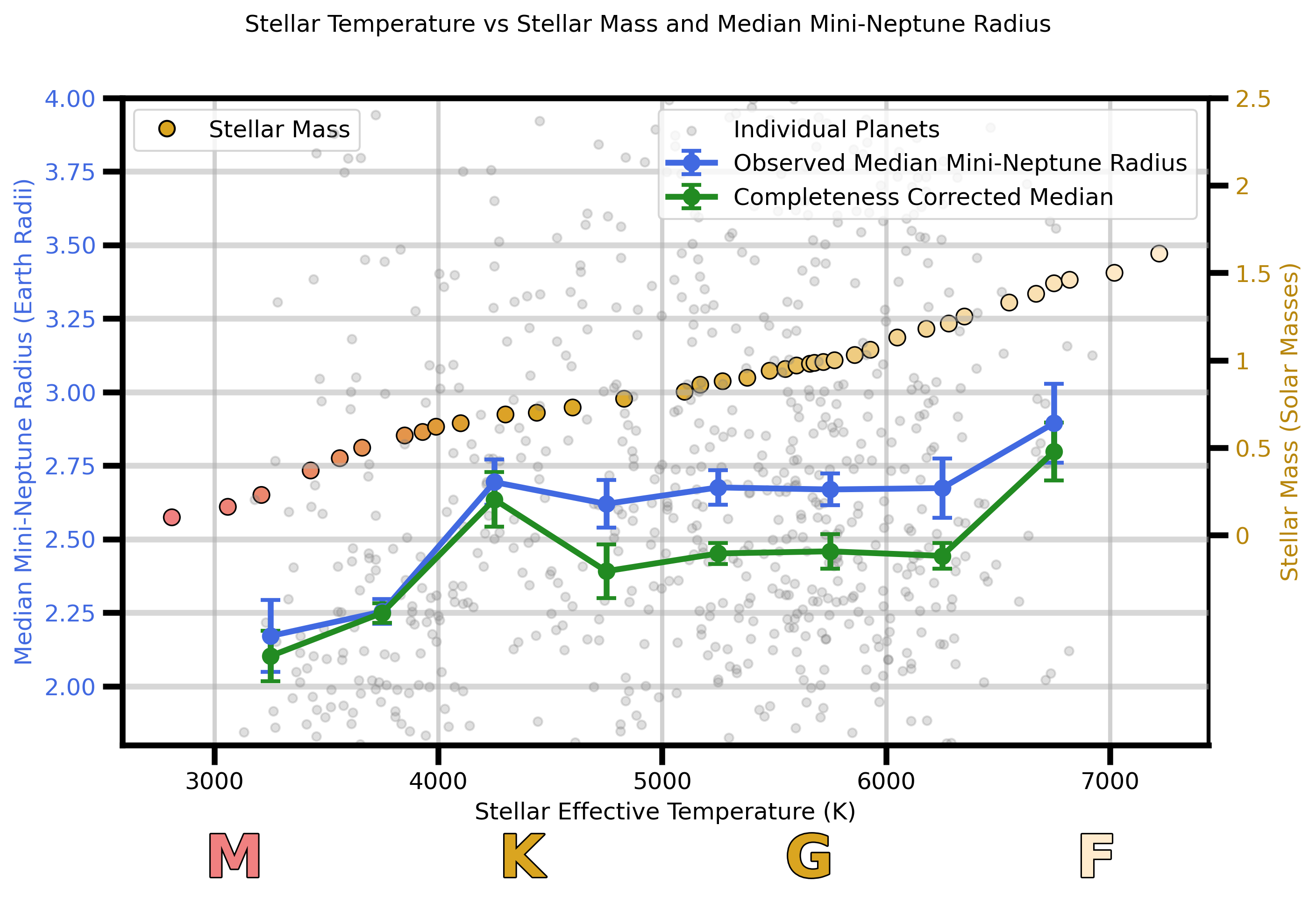}
\caption{Comparison of stellar effective temperature versus stellar mass and versus the median mini Neptune.  The grey dots in the background are the individual planets in the TOI sample across radius/stellar effective temperature space. Error bars are derived from bootstrapping.}
\label{fig:relation}
\end{figure*}

From these relative occurrence rates, we calculate the weighted median as shown in \autoref{fig:relation} of each stellar effective temperature bin by sorting the TOI stars by $w_i$ and calculating the first index at which half the cumulative weights has been reached. The uncertainty is calculated by performing 1000 iterations of bootstraps of the underlying weighted TOI sample and re-calculating the median.

In \appref{sec:appendix_radii}, we include a discussion about the potential effects of inaccurate stellar radii on our completeness corrected sample. After testing with homogeneously calculated stellar radii, we expect this to have a negligible effect on our results. We explore the potential effect of unresolved binaries in \appref{sec:appendix_binaries}, which we find to be consistent across spectral type. We discuss the false positive probabilities for the TOI candidate list in \appref{sec:appendix_fpp}. Lastly, we discuss the effects of multiplicity on the inferences that can be made based on our results in \appref{sec:multiplicity}.

\section{Results}
\label{sec:results}

We analyze the observed mini-Neptune radii distribution from \autoref{fig:relation}. We use the median because it is robust to log versus linear scaling. In the observed dataset, the median planet radius increases from 2.2 to 2.7 from 3250 K to 4250 K, consistent with an increase of stellar mass from .26 to .68 in those same bins. Similarly, the median planet radius increases from 2.7 to 2.9 from 6250 K to 6750 K, consistent with an increase of stellar mass from 1.20 to 1.44 in those same bins. However, between 4250 and 6250 K the median radius decreases from 2.70 to 2.67, inconsistent with the increasing stellar mass from .68 to 1.20 in this range. 

We observe that the expected stellar mass-planet radius dependence exists, but that this only becomes apparent at the extreme ends of the main sequence, for M and F stars, and not for the intermediate sized stars (G and K stars). It is possible that there are separate regimes, and that there is a flattening of the slope between 4000-6500K. The slope across 3000K-4000K is 4.9e-4 Rearth/K, while the slope between 4000K-6500K is -.16e-4 Rearth/K. The slope between the last two temperature bins, 6000K-7000K, is 4.4e-4 Rearth/K.

Due to the expected scaling between stellar mass and disc mass \citep{Pascucci2016, Andrews2013}, disc mass and available planetary building block material, and planetary mass and planetary radius \citep{Raymond2004, Burn2024}, we have included the stellar mass versus stellar effective temperature as published in \cite{Pecaut2013} for comparison to the median mini-Neptune radius in \autoref{fig:relation}.

\begin{figure}
    \includegraphics[width=\linewidth]{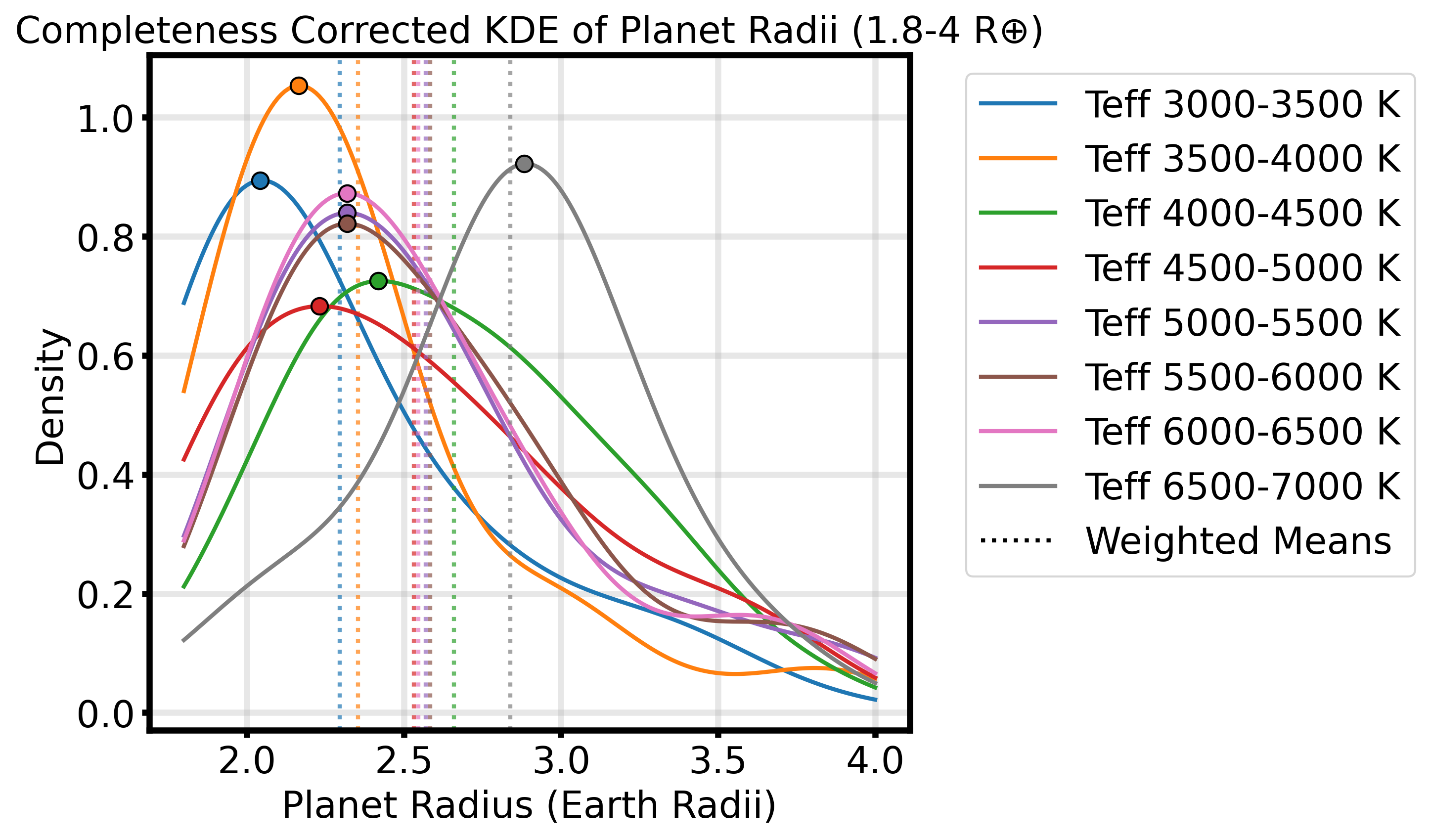}
    \caption{We show the means of the completeness-corrected mini-Neptune distribution, as well as KDEs for the sample at different stellar effective temperature bins, using the bandwidth factor ``silverman.''}
    \label{fig:kde}
\end{figure}

In \autoref{fig:kde}, we include a KDE visualization alongside mean values of the completeness corrected mini-Neptune distribution, based on the injection and recovery study done, as detailed in \autoref{sec:injection_recovery}.

We include completeness corrected planet median values for the three regimes in \autoref{tab:radius_teff}. 

\begin{table}
\centering
\caption{Completeness corrected median planet radius as a function of stellar effective temperature. Errors are derived from bootstrapping.}
\label{tab:radius_teff}
\begin{tabular}{lc}
\hline
$T_{\mathrm{eff}}$ range (K) & Median $R_p$ ($R_\oplus$) \\
\hline
3000--4000 & $2.2169 \pm 0.0589$ \\
4000--6500 & $2.5007 \pm 0.0396$ \\
6500--7000 & $2.7978 \pm 0.1100$ \\
\hline
\end{tabular}
\end{table}

The completeness correction decreases the radii of mini-Neptunes, for stars hotter than 4500 K by, on average, 6.2\%, but barely affects the cooler stars. After adding completeness corrections, the slope of the trend does not change significantly.

\begin{figure*}
    \centering
    \includegraphics[width=\textwidth]{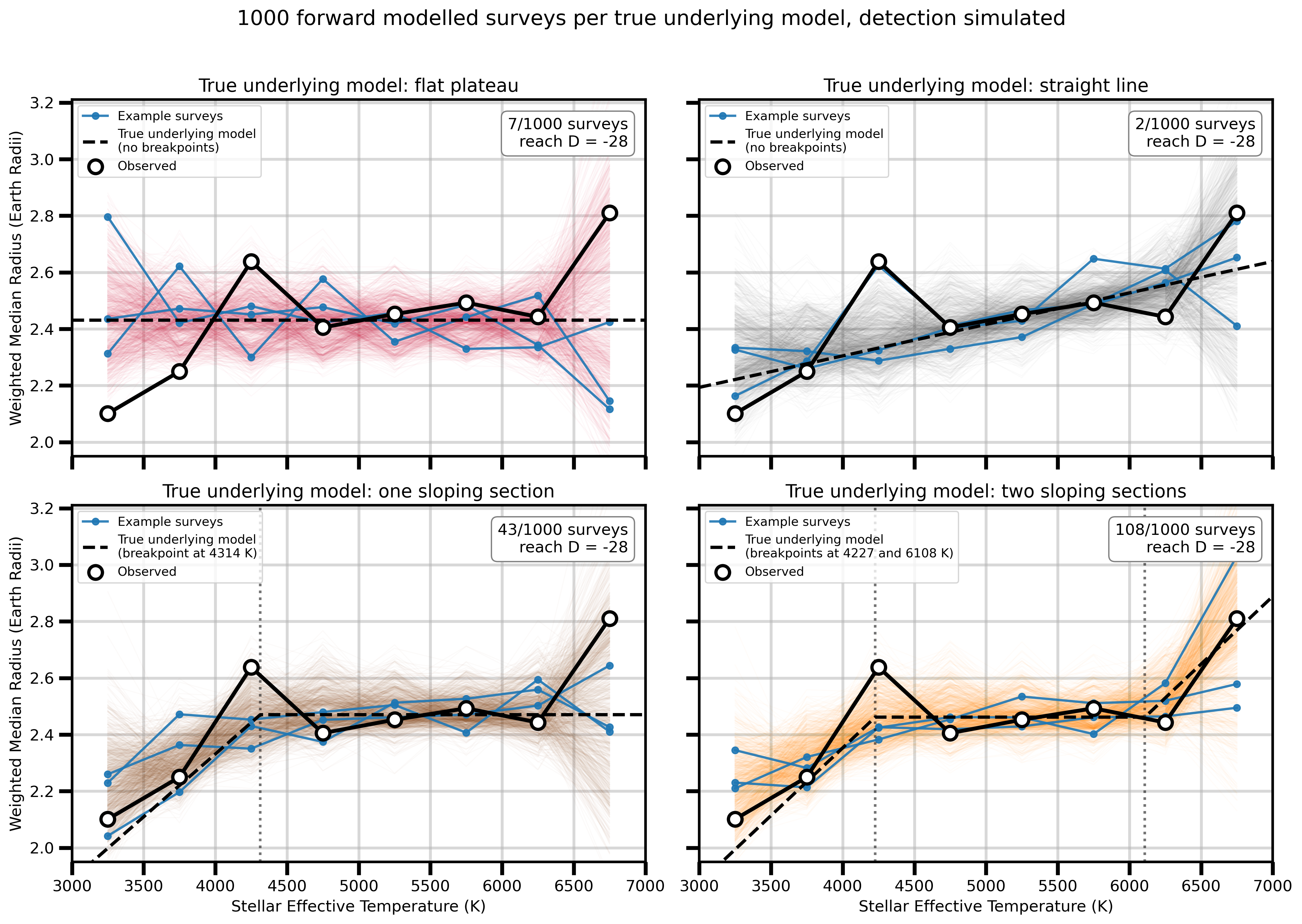}
    \caption{Visualization of the weighted medians of each of the 1000 samples generated for each of four underlying models: flat plateau, straight sloped line, plateau with one sloping section, and plateau with two sloping sections. In blue are discrete examples of binned medians for visualisation purposes (the null hypothesis tests are not conducted on the binned points. They are conducted directly on the data points. The bins are included for visualisation only.) This plot shows the variability among different samples. An example of an individual sample for each underlying model is shown in \autoref{fig:example_surveys}.}
    \label{fig:forward_medians}
\end{figure*}

 As shown in \autoref{fig:relation}, across stellar effective temperature for mini-Neptune size, we observe a flatter section between slopes, with breakpoints around 4250K and 6250K. In order to determine the significance of these trends, we conduct a null hypothesis test to rule out that the distribution is a straight line (horizontal or with a slope), following the approach from \cite{Vaughan2010}. In order to do this, we generate 1000 sample surveys for each underlying model: a flat straight line, a sloped line, a plateau with one slope towards the cool end, a plateau with slopes on both ends, shown in \autoref{fig:forward_medians}. The two former, unstructured models are to check that the observed sample is unlikely to be reproduced by a simple, unstructured distribution shape, and the latter two are to show that the observed sample can be reproduced using the structured underlying distribution shapes.

The sample datasets are generated by modifying the radii of our observed 673 TOI planets to generate samples that reflect each of the four underlying models. This is done by 1) generating one of the four underlying median radius models as a best fit to the original data (free parameters are y-intercept, slope, and breakpoints, as applicable), 2) collecting an array of the scatter about the fitted median, 3) placing all the planets at the fitted median, keeping their temperatures, 4) adding scatter back in based on the scatter array from step 2, but drawn probabilistically for the radius the planet ends up at, based on the completeness maps in order to account for the likelihood of observing the planet, also multiplying by the weight of the original planet in order to account for the probability of the planet existing in the first place, 5) Once the new sample has been generated, the planets are re-weighted based on the completeness maps. This process leaves us with new samples based on the original sample that are similarly distributed and weighted, but around the underlying model. A visualisation of this process is shown in \autoref{fig:samples_steps}.
 
 For this sample generation, only the radii are changed, with planet temperatures and periods held in place. The null hypothesis test is conducted directly on the individual datapoints, not on the binned data. When we conducted model comparison with the binned data, there was not consistent statistical significance between preference for the null hypotheses and more structured models. We include the binned example survey medians and observed medians for readability in \autoref{fig:forward_medians}. Examples of individual samples for each model are shown in \autoref{fig:example_surveys}.

\begin{figure}
    \centering
    \includegraphics[width=.48\textwidth]{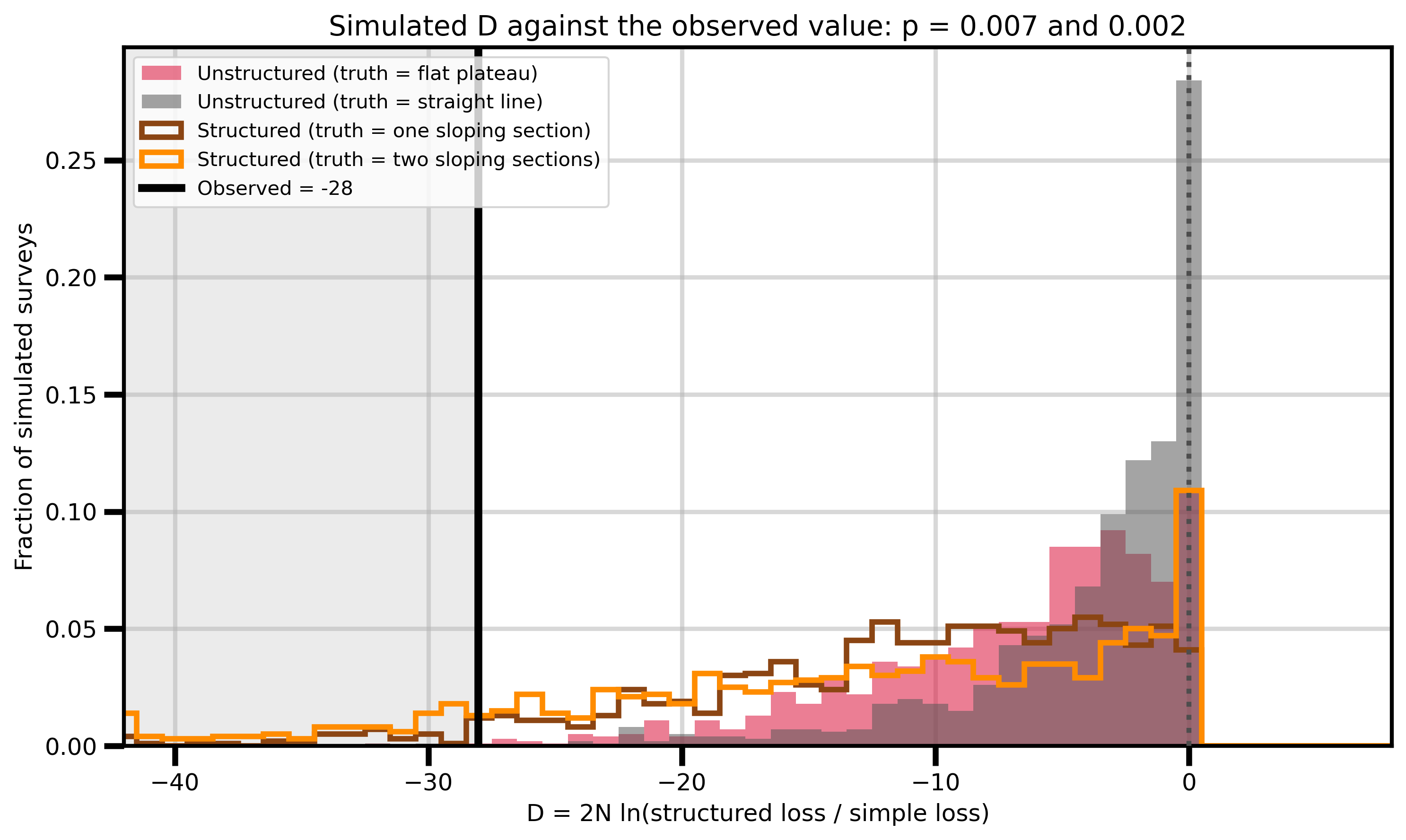}
    \caption{The D statistic as described in \autoref{eq:dstat}, as calculated for each of the four underlying models. In most cases, the best structured model outperforms the best unstructured model (negative $D$), but this is not necessarily an indicator that the structured case is truly better. It may just fit the noise better. Up until roughly $D = -19$, the best unstructured and structured models are statistically indistinguishable. However, past $D = -28$, where our true observed sample lies, it is statistically unlikely $p \leq 0.007$ that an unstructured underlying model would reproduce such a large preference for a structured model.}
    \label{fig:null_hypothesis}
\end{figure}

With the sample survey data in hand, we calculate the likelihood ratio statistic (which we refer to as the D statistic) of every model compared to every dataset, as shown in \autoref{fig:null_hypothesis}. It measures the total weighted absolute deviation of the sample compared to each model, and compares the best-fitting structured and unstructured models based on the minimisation of the total weighted absolute deviation. Using the convention from \cite{Protassov2002}, their equation 5, we calculate the likelihood ratio statistic as 

\begin{equation}
    D = 2N \ln \left(
      \frac{\textstyle\sum_i w_i | R_i - f_{\rm S}(T_i) |}
           {\textstyle\sum_i w_i | R_i - f_{\rm U}(T_i) |} \right)
    \label{eq:dstat}
\end{equation}

\noindent where $N = 673$ is the number of planets, $w_i$ is the completeness weight of planet $i$, $R_i$ is the radius of planet $i$, and $f_{\rm U}/f_{\rm S}(T_i)$ is the radius of the best fitting model at the effective temperature of the host star for planet $i$, using the best overall structured model $\rm S$ or unstructured model $\rm U$. Negative $D$ means that the structured model fits better.

The D statistic is a measure of how well the best structured model fits the data compared to the best unstructured model. Out of the 1000 sample datasets generated with an underlying horizontal line or straight slope, only 7 and 2 samples respectively cross the observed D statistic value of -28, where we observe that much less loss from the structured models than the simple models. This means that the D statistic of the observed data would only be reproduced by a true underlying unstructured model 7 and 2 times out of 1000. For the structured models with one or two sloping sections, the samples cross the D statistic observed value 44 and 108 times out of 1000 samples for each model respectively, as shown in \autoref{tab:dstat}. This means that the D statistic of the observed data would be reproduced by a true underlying structured model 44 and 108 times out of 1000. By using this method, we account for additional flexibility granted by models with more parameters. In general, the models with more parameters result in better fits (as shown by all model comparisons resulting in $D \leq 0$). However, our observations reach a negative $D$ that is highly unlikely to be reproduced by model complexity alone. This is shown by very few pink (7/1000) and grey (2/1000) simulated surveys crossing the threshold of $D < -28$ in \autoref{fig:null_hypothesis}.

\begin{table}
    \caption{We present the likelihood ratio statistics ($D$) of our models, as calculated from \autoref{eq:dstat}. The observed $D$ value is $-28$. A more negative value of $D$ means that the structured models are more favoured over the unstructured models. The two null hypothesis tests check what fraction of the time our observed $D$ value is reproduced or exceeded by data without structure. The consistency checks are done to see how often the structured models reproduce the observed $D$.}
    \label{tab:dstat}
    \setlength{\tabcolsep}{3pt}
    \small
    \begin{tabular}{lrrr}
        \hline
        Underlying model & Median $D$ & Surveys & Fraction \\
                         &            & reaching $D_{\rm obs}$ &          \\
        \hline
        \multicolumn{4}{l}{\textit{Null hypotheses}} \\
        \quad Flat plateau                  & $-3.87$  & 7/1000   & 0.007 \\
        \quad Straight line                 & $-1.98$  & 2/1000   & 0.002 \\
        \multicolumn{4}{l}{\textit{Consistency checks}} \\
        \quad Plateau + one slope & $-9.29$ & 44/1000 & 0.044 \\
        \quad Plateau + two slopes & $-11.18$  & 108/1000 & 0.108 \\
        \hline
    \end{tabular}
\end{table}

Based on the null hypothesis test, the decrease in planet size for M dwarfs is robustly detected because the unstructured models are rejected with $p \leq 0.007$, though the increase in planet size for F stars remains tentative and requires confirmation with additional data. This is because, despite the fact that we can differentiate between the underlying pattern being structured or unstructured, within structured or unstructured models, we cannot claim that the models are differentiable with the current sample. It is possible that even more structure in the data exists, but for this work we only set out to show that an unstructured underlying distribution (flat line, sloped line) is disfavoured.



\begin{figure*}
    \centering
    \includegraphics[width=\linewidth]{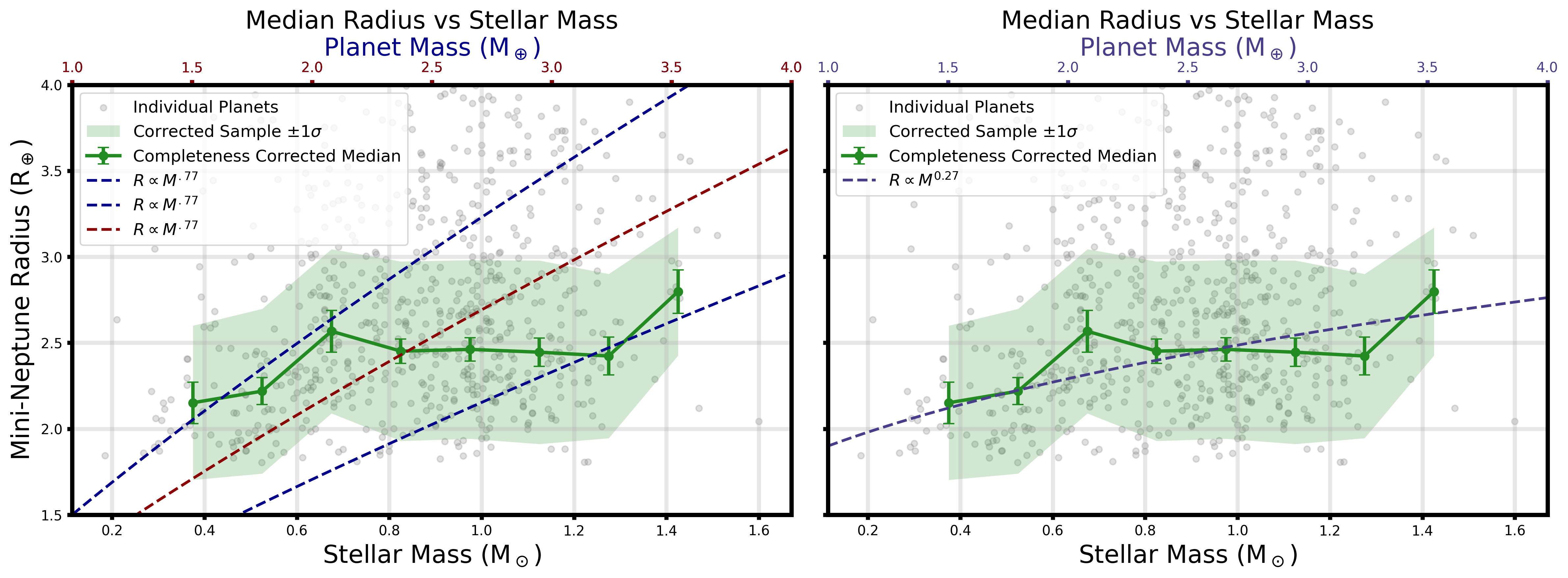}
    \caption{Mini-Neptune median relationship and stellar mass, for a comparison of two different planet mass-planet radius relationships. (Left) Comparison to \protect\cite{Wolfgang2016}, $R \propto M^{0.77}$, showing that it fits well at the extremes of the main sequence but performs poorly in the middle. (Right) Comparison to \protect\cite{Muller2024}, $R \propto M^{0.27}$, showing that even a shallow mass-radius relationship does not reproduce the plateau. Error bars are derived from bootstrapping.}
    \label{fig:mass_relationships}
\end{figure*}
\section{Planet Formation Implications}
\label{sec:implications}

\subsection{Comparison to Existing Works}
\label{sec:comparison}
We aim to understand what gives rise to the apparent stellar dependence of planet radii. 
Our base expectation is that planet mass would scale positively with stellar mass. Since mass-radius relations of mini-Neptunes also find positive scaling relations between planet mass and radius, we therefore expect planet radius to scale with stellar mass. However, we note that there are indications that Neptune-sized planet radii may vary independently of planet mass when they are accompanied by outer giant planets \citep{Dolev2025, Chen2026}.

It is currently unknown whether stellar mass and planet mass would scale linearly or as a power law. For this analysis, we focus on the former case. Assuming a linear planet mass to stellar mass scaling, we compare with various planet mass-radius (MR) relations in the literature, such as the MR relationships reported by \cite{Muller2024}, \( R \propto M^{0.27} \), \cite{Wolfgang2016} \( R \propto M^{.77} \), and \cite{Chen2017} \( R \propto M^{0.59} \). 

Calculating the slopes across the planet radius - stellar mass relationship from \autoref{fig:mass_relationships},  the slope between 3000K-4000K is 1.43 Rearth/Msun. The slope between 4000K-6500K is -.229 Rearth/Msun. The slope between the last two temperature bins, 6000K-7000K, is 2.36 Rearth/Msun.

As shown in the left side of \autoref{fig:mass_relationships}, at the extreme ends of the main sequence, we are able to fit a steeper slope of $R \propto M^{.77}$ \citep{Wolfgang2016}, while the same slope does not fit well to the intermediate region of 4000-6500K. The right side of \autoref{fig:mass_relationships} shows that even the shallowest published planet mass-radius relationship of $R \propto M^{.27}$ \citep{Muller2024} does not reproduce the plateau in planet size between 4000-6500K.

We also fit an overall mini-Neptune planet radius - stellar mass relationship of
\begin{equation}
R_p \;=\; (2.542 \pm 0.034)\, R_\oplus
\left(\frac{M_\star}{M_\odot}\right)^{0.156 \pm 0.027}
\label{eq:rp_mstar}
\end{equation}
which is consistent with the slope of the radius valley with stellar mass in \cite{Parashivamurthy2025} as $R_p \propto M_\star^{0.12 \pm 0.06}$ which also uses TESS. However, it should be noted that \cite{Parashivamurthy2025} traces the slope of a different part of the radius distribution than the mini-Neptune peak. The mini-Neptune slope we calculate is lower than other works such as \cite{Petigura2022}, which finds a slope of $R_p \propto M_\star^{0.25 \pm 0.03}$ for the average mini-Neptune size using the California-Kepler Survey.

We observe a break/flattening of the slope in the planet radius - stellar effective temperature relationship between 4000-6500K (corresponding to .6-1.1 $M_\odot$) in \autoref{fig:relation}. Taking into account the observations from Kepler, which showed no planet radius relationship with spectral type in this region \citep{Mulders2015}, and the fact that none of the M-R slopes recreate the plateau, we propose that there may be a suppression of the slope in this region. More data is needed to reduce the error bars, and more modelling work is needed in order to determine exactly where the breakpoints in the models should be in order to improve their physical basis. In the next section, we explore some of these possible physical mechanisms.

\subsection{Exploration of Mechanisms to Explain Results}
\label{sec:mechanisms}
One possible mechanism that could change the expected planet radius-stellar mass relationship is atmospheric mass loss. This would occur because a planet of similar mass and period around a more massive star would receive a higher incident XUV flux compared to the same planet around a lower mass star, generating a negative correlation between planet size and stellar mass. Therefore, it is possible that between 4000K-6500K, the planets that form initially do trace the expected relationship, but that the more massive stars strip away the atmospheres more efficiently, leading to more massive planets having lighter hydrogen atmospheres, and thus smaller sizes expected for their mass compared to lower-mass stars. Above 6500K, it is possible that planets inflate again due to the lifetime XUV drop-off for F stars as described in \cite{Johnstone2021}. The analysis of this effect will be explored in an upcoming paper.  In order to determine if photoevaporation could explain the observed relationship, a combined modeling approach of planet formation and atmospheric evolution is necessary.

Another possible explanation is that the relation between planet and stellar mass is not linear. For example, disc masses are constrained over a large range (0.1-2 solar mass), but that among a narrower mass range (0.6-1 solar mass) they could actually be independent of stellar mass. More precise studies of disc mass distributions are necessary to investigate this idea. Similarly, planet formation models tend to show a trend between initial disc mass / stellar mass and planet mass \citep{Andrews2013, Pascucci2016}, but it may be possible to model systems where that is not the case.

Some other possibilities include that there are more water-worlds around M dwarfs \citep{Chakrabarty2026}, which have larger radii than purely rock and Hydrogen planets, or that planet migration leads to planets that have the similar radii in the spectral range 4000-6500K. Both of these ideas require more modeling of planet formation and migration to reproduce the trend.

The metallicity of stars may also play a role in our results. Around more metal-rich stars, the masses of planets are on average larger. Given that earlier type stars are more metal-rich on average, the relationship we observe could be due to a metallicity-mass and therefore a metallicity-radius relationship. There is some evidence that metallicity does not affect planet mass \citep{Wu2019}, but other studies indicate that there is a planet mass dependence on metallicity \citep{Owen2018}. It is therefore possible that our results are biased by metallicity, but there is not yet enough metallicity data on TESS stars to do this check. However, since we use TESS stars which are in the solar neighbourhood, we note that the ages of stars in our sample, and therefore metallicities, should be relatively similar.

\section{Conclusion}
\label{sec:conclusion}

We investigated how the median radius of TESS mini-Neptunes (1.8-4 Earth radii) planets changes with stellar mass, and accounted for detection efficiency.

Previously using Kepler, terrestrial planets (1-4 Earth radii) around stars with an effective temperature from 4000-6000K (M-F stars) appeared to stay around the same size \citep{Mulders2015}. Using the data from TESS, which spans stars of a broader range of stellar effective temperature (3000-7000K) than Kepler did, we are able to get a new view of an apparent relationship.

\noindent Our main conclusions are as follows:

\begin{enumerate}
    \item The median mini-Neptune radius scales with stellar mass at the extreme ends of the main sequence, between 3000\,K to 4000\,K detected robustly and between 6500\,K to 7000\,K detected tentatively, consistent with a linear mass--radius relation.

    \item There is a plateau or a region of shallower/negative slope in the scaling of mini-Neptune radius with stellar mass in the intermediate region, 4000\,K to 6500\,K, inconsistent with a linear mass--radius relation.

    \item We validate that these results are not the effect of observational bias by applying completeness corrections derived from an injection-and-recovery study.

    \item Overall, we fit a stellar mass--mini-Neptune planet radius relationship of
    $R_p \propto M_\star^{0.156 \pm 0.027}$. However, this does not trace the potential structure of the mini-Neptune radius distribution across spectral type.
\end{enumerate}

We offer multiple explanations for what may cause a plateau in mini-Neptune radius, including photoevaporative loss, non-linear stellar mass/planet mass scalings, and planet migration. Further analysis is necessary to constrain the mass-radius relationship observationally as a function of spectral type.

\section*{Acknowledgements}

We thank James Owen, Daniel Mortlock, and Yvonne Unruh for useful discussions that have helped inform and enrich this work. D.Y. has received support from the U.S. Student Fulbright Program and from an STFC PhD studentship.
G.D.M. acknowledges support from FONDECYT project 1252141 and the ANID BASAL project FB210003.
H.M.P acknowledges support from ANID (Beca de doctorado nacional) folio de postulacion 21241689.

The Geryon cluster at the Centro de Astro-Ingenieria UC was extensively used for the
calculations performed in this paper. ANID BASAL project FB21000, BASAL CATA PFB-06, the Anillo ACT-86,
FONDEQUIP AIC-57, and QUIMAL 130008 provided funding for several improvements
to the Geryon cluster.

\section*{Data Availability Statement}
The data underlying this article will be shared on reasonable request to the corresponding author.
\bibliographystyle{mnras}
\bibliography{main}

\appendix

\section{Accuracy of Stellar Radii}
\label{sec:appendix_radii}

\begin{figure}
\centering
\includegraphics[width=\columnwidth]{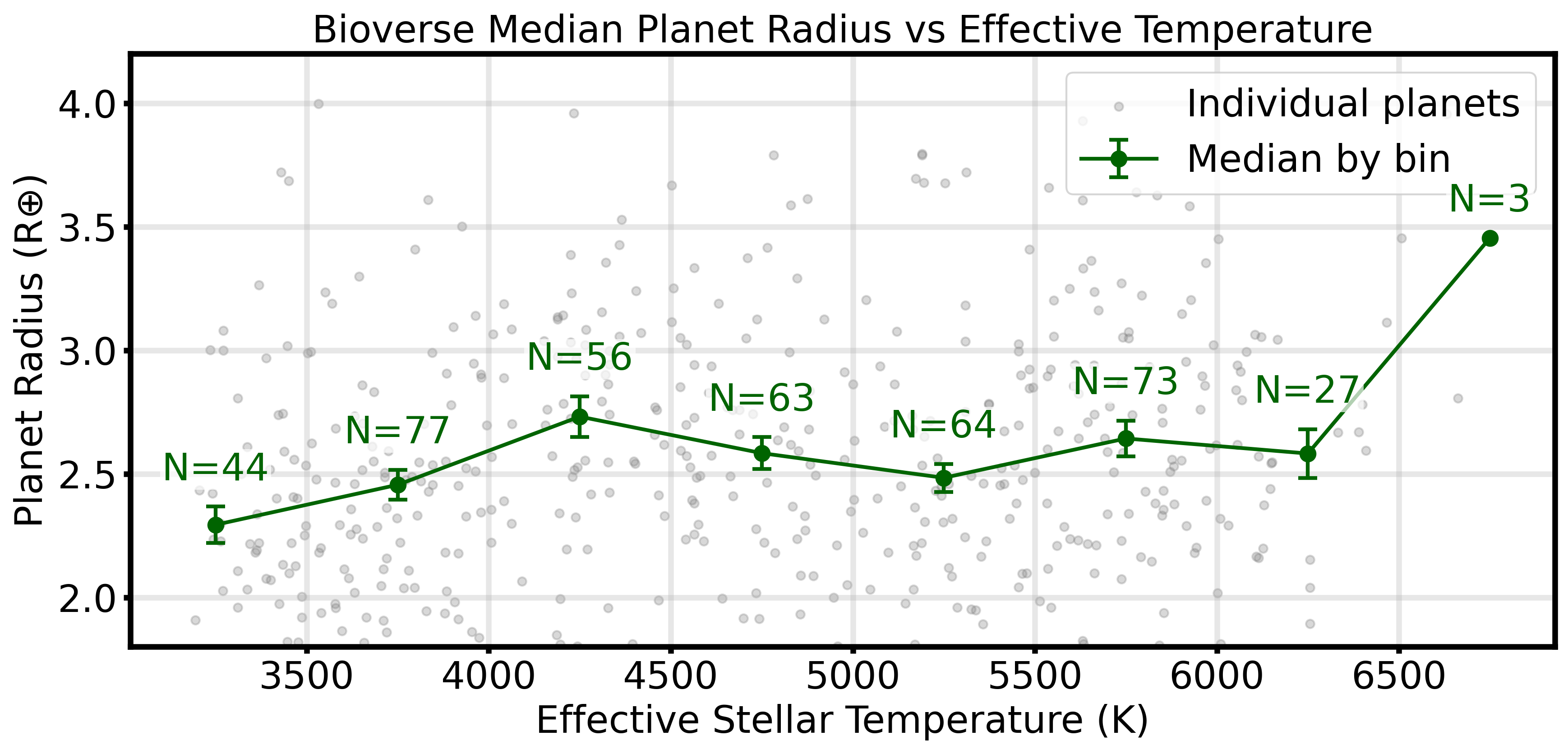}
\caption{Stellar Temperature versus median mini-Neptune radius using the homogeneously derived stellar parameters from the Bioverse catalogue \citep{Hardegree-Ullman2023}.}
\label{fig:bioverse}
\end{figure}

We acknowledge that the NASA Exoplanet Archive and TESS Input Catalog published stellar radii for are not homogeneously derived, possibly affecting our results. In order to demonstrate that the observed trends are not a result of inaccurately calculate stellar radii, in \autoref{fig:bioverse} we include a version of \autoref{fig:relation} using Bioverse homogeneously calculated stellar radii and effective temperatures \citep{Hardegree-Ullman2023}. This version is not completeness corrected, but as we demonstrate in \autoref{fig:relation}, the completeness corrections for this region of planet parameter space are relatively similar across spectral type.

\section{Binaries}

\label{sec:appendix_binaries}
\begin{figure}
    \centering
    \begin{subfigure}{0.48\columnwidth}
        \includegraphics[width=\linewidth]{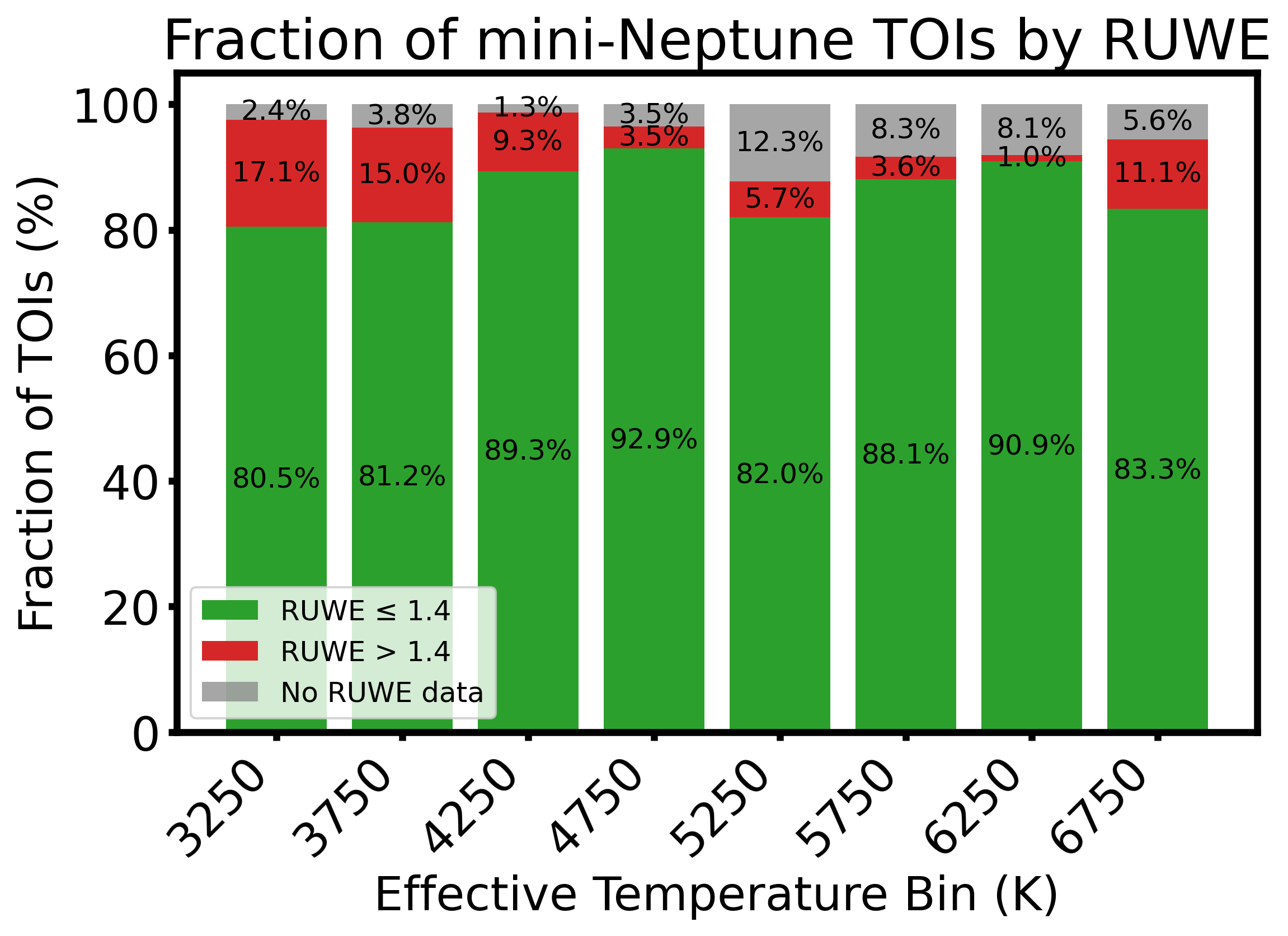}
        \caption{RUWE fraction for the TOI sample.}
        \label{fig:toi_ruwe}
    \end{subfigure}
    \hfill
    \begin{subfigure}{0.48\columnwidth}
        \includegraphics[width=\linewidth]{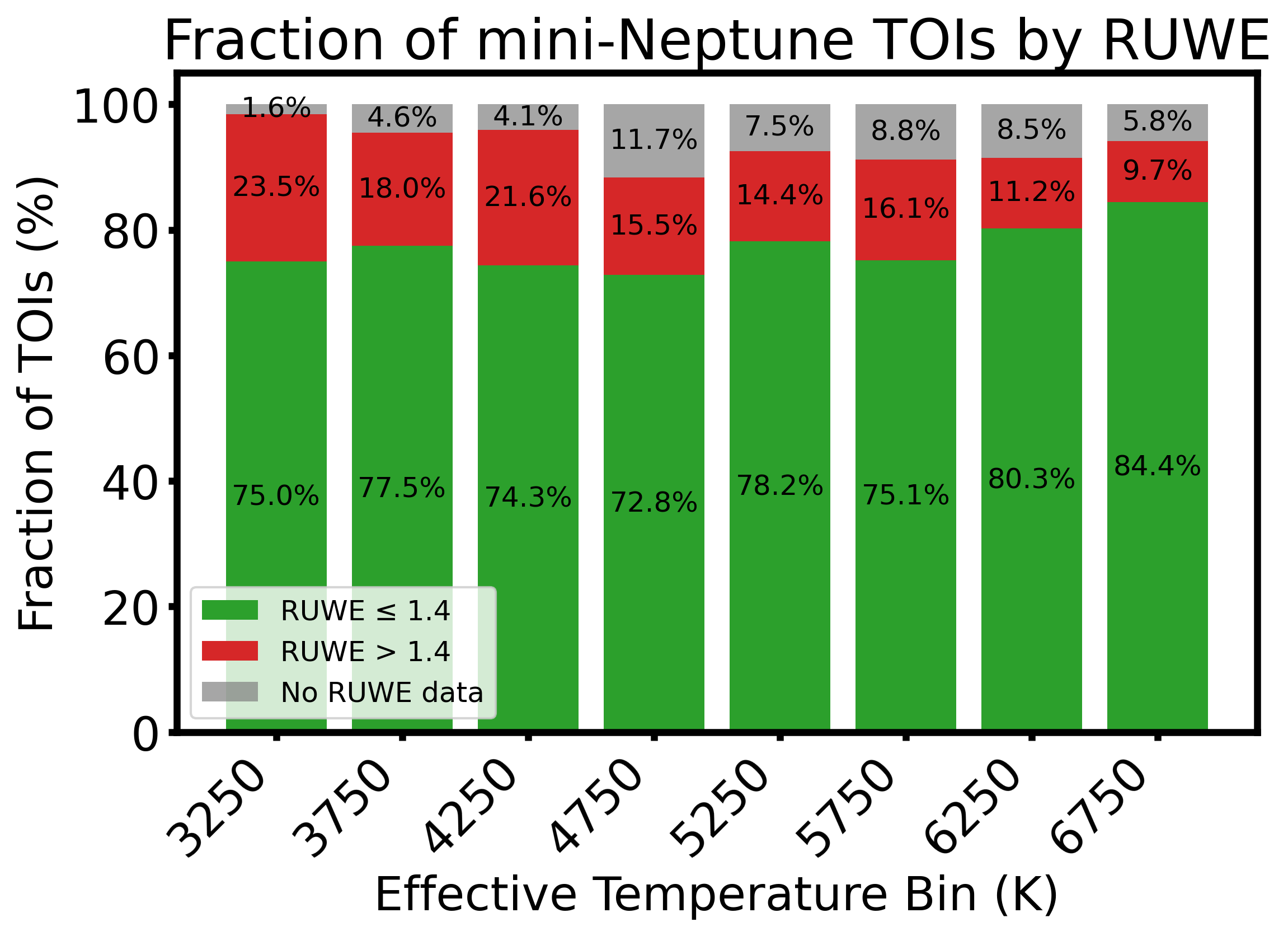}
        \caption{RUWE fraction for the control sample.}
        \label{fig:control_ruwe}
    \end{subfigure}
    \caption{Comparison of RUWE score across spectral type for our planetary sample and control sample used for injection and recovery. We note that the RUWE fraction is relatively consistent across spectral type.}
    \label{fig:ruwe_comparison}
\end{figure}

Due to the wide TESS aperture, lightcurves are likely to include contamination from other stars. The fraction of binary stars increases as a function of stellar effective temperature \citep{Kouwenhoven2009}, which could bias our results, as transit signals would be more suppressed around hotter- and therefore more frequently binary- stars. It has also been observed that there is a lack of a distinct valley between super-Earth and sub-Neptune populations amongst binary star populations \citep{Sullivan2026}. This lack of differentiation amongst mini-Neptunes around binary stars could potentially suppress our observed trend. Any biases that result from the inclusion of binaries would steepen the trend we see rather than flatten it, so we contend that binary stars should not hamper our results. We also include an analysis of RUWE score across spectral type of our sample in \autoref{fig:ruwe_comparison}, which stays relatively consistent across spectral type, further indicating that binary fraction should not significantly affect our results.

\section{False Positive Probabilities}
\label{sec:appendix_fpp}

Since we use TOI planet candidates for our analysis, rather than only confirmed planets, we analyze the expected impact of false positives. Using \texttt{triceratops} \citep{Giacalone2021}, we vet the 673 planet candidates and re-do the analysis with the vetted sample to see how that impacts the trend. This is derived from an analysis of overall TESS false positive probability (Parashivamurthy, in prep.). Removing likely false positives from our sample, the trend that we observe remains unaffected.

\section{Multiplicity}
\label{sec:multiplicity}

We assume that the planetary mass scales with disc and stellar mass, but it is important to account for the fact that the mass budget may form into multiple planets and therefore, that the average planet size may not reflect the amount of mass in the disc. $\sim$25\% of planets in our sample are part of confirmed multi-planetary systems. When we remove those planets from our sample, the trend is unaffected.



\section{Sample Generation for Model Comparison}
\label{sec:sample_model_comparison}

We provide supplementary figures that show more detail of the process of sample generation for the null hypothesis tests. 

\begin{figure*}
    \centering
    \includegraphics[width=.9\textwidth]{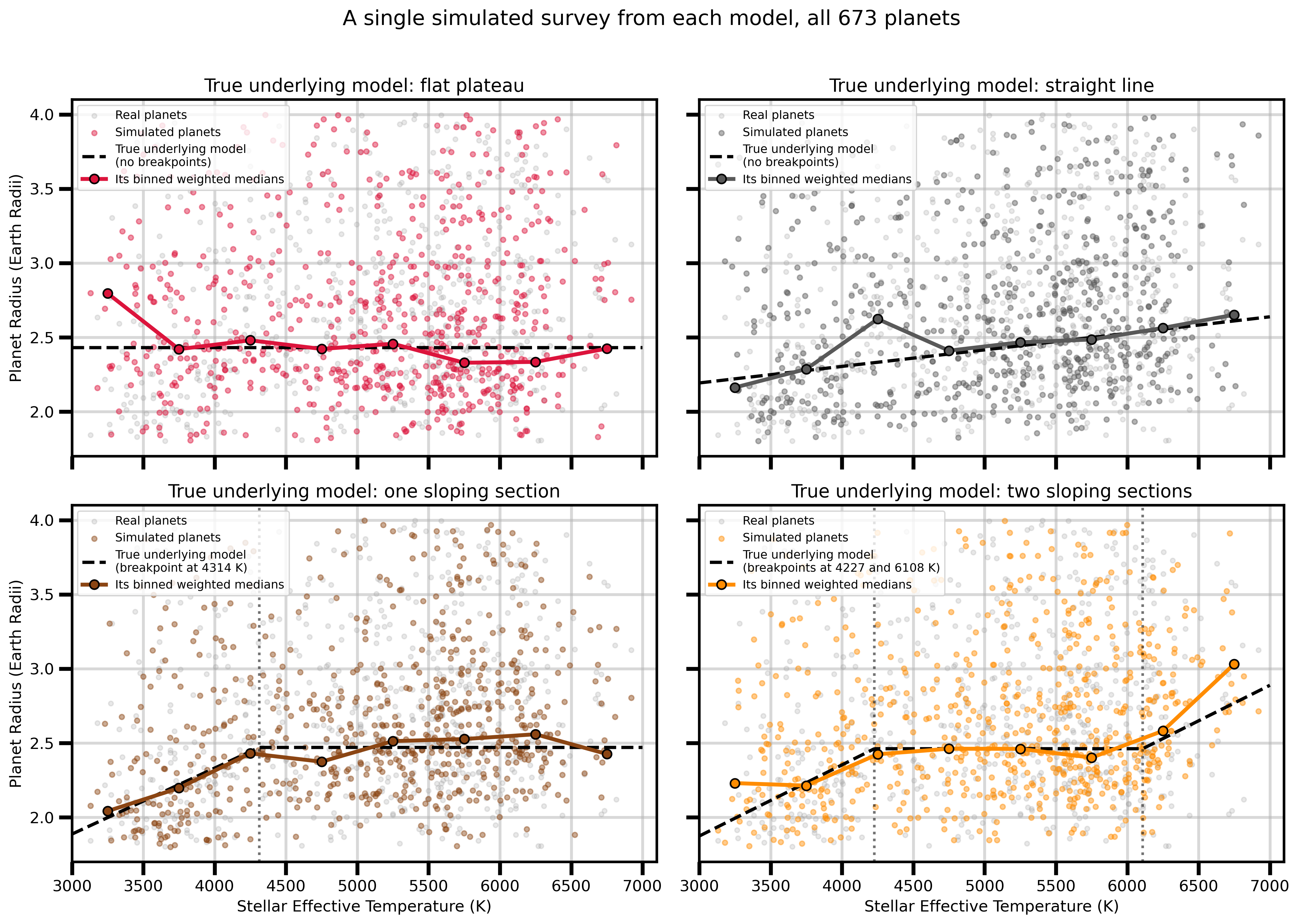}
    \caption{Individual samples (one out of 1000), generated based on four different underlying models: flat plateau, straight line, plateau with one slope, and plateau with two slopes. These datapoints represent one sample of 1000 as shown by \autoref{fig:forward_medians}. }
    \label{fig:example_surveys}
\end{figure*}

\begin{figure*}
    \centering
    \includegraphics[width=.9\textwidth]{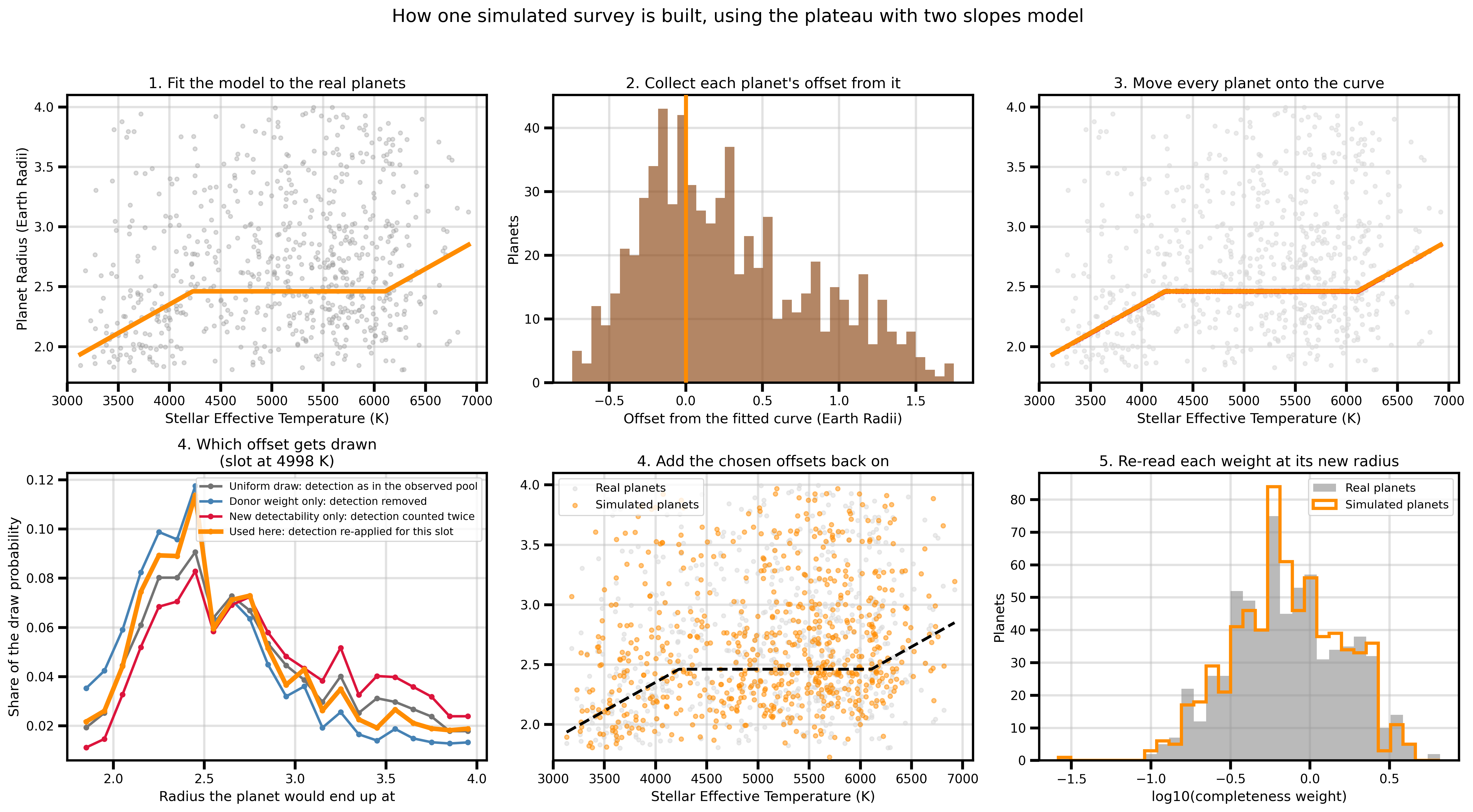}
    \caption{This is a step-by-step guide of the process we use to generate new samples that resemble our 673 TOI planets, with shifted medians based on different underlying models. Panel 4 shows different ways of re-drawing the distribution using weights, versus the one used for this analysis: accounting for the detectability of the donor planet and for the detectability of the new planet.}
    \label{fig:samples_steps}
\end{figure*}

\end{document}